\documentclass[letterpaper]{article}

\usepackage[T1]{fontenc}

\usepackage{geometry}
\usepackage{setspace}

\usepackage[style=chem-acs,maxbibnames=99,articletitle=true,abbreviate=true]{biblatex}
\usepackage{graphicx}
\usepackage{float}
\usepackage{booktabs}
\usepackage{siunitx}
\DeclareSIUnit\bar{bar}
\newfloat{scheme}{htbp}{los}
\floatname{scheme}{Scheme}
\floatname{chart}{Chart}
\newfloat{graph}{htbp}{loh}
\usepackage[normalem]{ulem}

\usepackage{chemformula} 
\usepackage[version = 4]{mhchem} 

\usepackage{authblk}
\author[1]{Alice Bremerich*}
\author[1]{Paulus Aleksa}
\author[1]{Robin Ohmann}
\author[1]{Carsten Busse}
\affil[1]{Department Physik, Universität Siegen, 57068 Siegen, Germany}

\title{Sulfur Adsorption on Ir(111) and Intercalation at the Graphene/Ir(111) Interface}
\date{*Email: alice.bremerich@uni-siegen.de}

\begin{document}

\maketitle

\begin{abstract}
Detailed knowledge of chalcogen adsorption on metal surfaces is essential for controlling the preparation of complex atomically thin materials, such as transition metal dichalcogenides (TMDCs) and their heterostructures. Furthermore, chalcogens can serve as intercalants to modify the interaction between 2D materials and their substrates. Here, we investigate the adsorption of elemental sulfur on pristine Ir(111), which has proven to be an excellent substrate for the growth of TMDCs on a graphene buffer layer. The resulting superstructures are characterized by low-energy electron diffraction (LEED), while Auger electron spectroscopy (AES) is used to quantify the S coverage $\Theta_{\mathrm{S}}$ for each preparation and to calibrate the sulfur source as a function of sulfur pressure and deposition time. We identify three distinct structural regimes, including a $(\sqrt{3}\times\sqrt{3})\mathrm{R}30^\circ$ superstructure, an intermediate domain wall phase, and a $\mathrm{c}(4\times 2)$ superstructure. By correlating the diffraction patterns with the sulfur coverage, we establish a quantitative calibration of the sulfur source that enables controlled preparation of these structures. Furthermore, we demonstrate that the same S superstructures can be formed beneath graphene, although approximately four orders of magnitude higher sulfur exposure is required compared to bare Ir(111). This demonstrates that graphene acts as an effective barrier to S intercalation.
\end{abstract}

\section*{Keywords}

sulfur adsorption, Ir(111), surface superstructures, LEED, AES, graphene


\section{Introduction}

Controlled deposition of sulfur from the vapor phase onto clean, well-defined surfaces is a key step in the growth of two-dimensional transition metal disulfides (TMDSs) \cite{helveg_atomic-scale_2000,hall_molecular_2018,choudhury_epitaxial_2020}, but also for other materials as iron sulfides \cite{shigekawa_dichotomy_2019}, and chalcogenide perovskites such as BaZrS$_3$ \cite{sadeghi_making_2021}. This field builds upon earlier surface-science studies, which established the structures and bonding of sulfur on metal surfaces \cite{salmeron_leed-aes_1983, pisarra_coverage_2018, muller_domain_1995, dennert_ordered_1992, schwennicke_structure_1994, jürgens_adsorbate_1994, wong_tensor_1996, foord_sulphur_1985, yoon_leed_1998, berndt_leed_1982, kelly_adsorption_1988, lerotholi_adsorption_2006, williams_adsorption_1979, kuntze_adsorbate-induced_2000, chan_structure_1979, pielic_sulfur_2020, heegemann_adsorption_1975, fischer_adsorption_1977, lustemberg_spontaneously_2008,biener_sulfur-induced_2007, mcguirk_au111_2013, yu_structure_2007}. These well-defined surfaces serve as model system for heterogeneous catalysis, where strongly adsorbed sulfur containing species can modify or block active surface sites and thereby cause catalyst deactivation, commonly referred to as sulfur poisoning \cite{bartholomew_mechanisms_2001}. The adsorption of sulfur on metal surfaces can result in a variety of ordered superstructures with the resulting structures strongly depending on the S coverage, the S source and the chemical composition and crystallographic orientation of the substrate, see Table \ref{Tab_S_structures_references} for an overview.

\begin{table*}[t]
    \centering
    \caption{Reported sulfur superstructures on selected
    transition-metal surfaces and the corresponding sulfur sources.}
    \label{Tab_S_structures_references}
    \begin{tabular}{llll}
        \hline
        Substrate & Observed S structures (in order of increasing coverage)
        & S source & References \\
        \hline

        Mo(100) &
        $(1\times2),\, \begin{pmatrix}2&-1\\1&1\end{pmatrix},\, \mathrm{c}(4\times2)$ &
        $\mathrm{H_2S}$, $\mathrm{Ag_2S}$ & \cite{salmeron_leed-aes_1983} \\

        Ru(0001) &
        $\mathrm{p}(2\times2),\,(\sqrt{3}\times\sqrt{3})\mathrm{R}30^\circ,\,
        \mathrm{c}(4\times2),\,(\sqrt{7}\times\sqrt{7})\mathrm{R}19.1^\circ$ &
        $\mathrm{H_2S}$,$\mathrm{Ag_2S}$ &
        \cite{pisarra_coverage_2018,muller_domain_1995,
        dennert_ordered_1992,schwennicke_structure_1994,
        jürgens_adsorbate_1994} \\

        Rh(111) &
        $(\sqrt{3}\times\sqrt{3})\mathrm{R}30^\circ,\,
        \mathrm{c}(\sqrt{3}\times\sqrt{7}),\,\mathrm{c}(4\times2)$ &
        $\mathrm{H_2S}$,$\mathrm{Ag_2S}$ &
        \cite{wong_tensor_1996,foord_sulphur_1985,yoon_leed_1998} \\

        Pd(100) &
        $\mathrm{c}(2\times2)$ &
        $\mathrm{H_2S}$ & \cite{berndt_leed_1982} \\

        Re(10$\bar{1}$0) &
        $\mathrm{p}(2\times2),\, \mathrm{p}(1\times2)$ &
        $\mathrm{Ag_2S}$ & \cite{kelly_adsorption_1988} \\

        Re(0001) &
        $\mathrm{p}(2\times2),\,
        (3\sqrt{3}\times3\sqrt{3})\mathrm{R}30^\circ,\,
        \begin{pmatrix}3&1\\1&3\end{pmatrix},\,
        (2\sqrt{3}\times2\sqrt{3})\mathrm{R}30^\circ$ &
        $\mathrm{Ag_2S}$ & \cite{kelly_adsorption_1988} \\

        Ir(100) &
        $\mathrm{p}(2\times2),\, \mathrm{c}(2\times2)$ &
        $\mathrm{H_2S}$ & \cite{lerotholi_adsorption_2006} \\

        Ir(110) &
        $\mathrm{p}(2\times2),\, \mathrm{c}(4\times2)$ &
        $\mathrm{H_2S}$, &
        \cite{williams_adsorption_1979,kuntze_adsorbate-induced_2000} \\

        Ir(111) &
        $(\sqrt{3}\times\sqrt{3})\mathrm{R}30^\circ,\,
        \mathrm{c}(4\times2)$ &
        $\mathrm{H_2S}$, $\mathrm{FeS_2}$ &
        \cite{chan_structure_1979,pielic_sulfur_2020} \\

        Pt(100) &
        $\mathrm{p}(2\times2),\, \mathrm{c}(2\times2)$ &
         $\mathrm{H_2S}$,$\mathrm{Ag_2S}$ &
        \cite{heegemann_adsorption_1975,fischer_adsorption_1977} \\

        Pt(111) &
        $\mathrm{p}(2\times2),\,
        (\sqrt{3}\times\sqrt{3})\mathrm{R}30^\circ,\,
        \begin{pmatrix}4&-1\\-1&2\end{pmatrix}$ &
         $\mathrm{H_2S}$,$\mathrm{Ag_2S}$ &
        \cite{heegemann_adsorption_1975,fischer_adsorption_1977} \\

        Au(111) &
        $(5\times5),\,
        (\sqrt{3}\times\sqrt{3})\mathrm{R}30^\circ$ &
        $\mathrm{H_2S}$,$\mathrm{Ag_2S}$,$\mathrm{Na_2S}$,$\mathrm{SO_2}$ &
        \cite{lustemberg_spontaneously_2008,
        biener_sulfur-induced_2007,
        mcguirk_au111_2013,yu_structure_2007} \\
        \hline
    \end{tabular}
\end{table*}

Co-depositing a metal can result in the growth of transition metal disulfides (TMDSs). By far the best studied system is MoS$_2$/Au(111) \cite{helveg_atomic-scale_2000, gronborg_synthesis_2015, silva_spatial_2022}, but also other sulfides as WS$_2$ \cite{dendzik_growth_2015} or TaS$_2$ \cite{sanders_crystalline_2016, silva_structure_2021} up to their lateral heterostructures \cite{mehlich_dislocation-free_2024} and other surfaces as Ag(111) \cite{tumino_hydrophilic_2021}, Ag(110) \cite{bignardi_anisotropic_2021}, or Cu(111) \cite{kim_toward_2011} have been investigated. While 2DMs of high structural quality can be prepared, substrate interactions may alter specific properties of the TMDSs to an undesirable extent. This can be cured by a graphene buffer layer, specifically graphene on Ir(111), which constitutes a substrate that simultaneously allows high-quality epitaxy \cite{hall_molecular_2018}, enables application of surface-science methods, and renders the TMDSs quasi-freestanding \cite{murray_comprehensive_2019}.  Therefore, already several systems as MoS$_2$, TaS$_2$, WS$_2$ \cite{hall_molecular_2018}, NbS$_2$ \cite{ knispel_engineering_2025}, and VS$_2$ \cite{van_efferen_2d_2024} as well as $p-n$-like semiconductor heterostructures \cite{pielic_electronic_2021} have been successfully prepared and characterized on gr/Ir(111).

For the growth of sulfides, the deposited S atoms have to reside on top of epitaxial graphene. However, they can also intercalate between the carbon layer and its substrate (Ir(111) \cite{pielic_sulfur_2020}, Ru(0001) \cite{gavito_thesis_2016}), in turn modifying graphene's properties. In general, graphene acts as a barrier for adsorbates, so that extended graphene can only be intercalated through defects \cite{petrovic_mechanism_2013}. Consequently, high-quality graphene can even protect delicate electronic surface states against exposure to ambient \cite{varykhalov_ir111_2012}. Once intercalated, enabled for example by only partial graphene coverage, the additional species can significantly weaken the interaction between the overlayer and the substrate \cite{silva_lifting_2019} and induce strong doping of graphene \cite{schroder_core_2017}. Furthermore, the associated charge transfer can modify the electronic structure of TMDSs on top \cite{pielic_probing_2024} which has been termed contactless chemical doping \cite{van_efferen_metal-insulator_2022}.

Different approaches have been employed to supply sulfur under ultrahigh vacuum conditions. H$_2$S \cite{helveg_atomic-scale_2000, chagas_nucleation_2023} and organic sulfur containing molecules, such as dimethyl disulfide (DMDS) \cite{furlong_surface_2010,rufael_adsorption_1998} are common gaseous precursors, but have to be decomposed by a catalytically active substrate \cite{alfonso_first-principles_2008}. Sulfur can also be supplied by thermal decomposition or sublimation of sulfur containing solids such as FeS$_2$ \cite{pielic_sulfur_2020}. In the present study, we use a valved sulfur source, where elemental sulfur is evaporated from S powder \cite{pielic_electronic_2021, pielic_probing_2024}. The sulfur vapor is passed through a high-temperature cracker to break down the S chains to mainly S and S$_2$.

Here, we study the adsorption of S on Ir(111) as well as the adsorption on and the intercalation in graphene-covered Ir(111), employing a valved sulfur source. The motivation for this work is fourfold: As a late transition metal, pristine Ir can serve as a model system for heterogeneous catalysis, gr/Ir(111) is an important substrate for TMDSs, intercalation is a versatile tool to modify graphene's properties, and, finally, a thorough characterisation of a specific sulfur source is mandatory for its successful implementation in a preparation process for sulfides. In previous studies on S/Ir(111), a $(\sqrt{3}\times\sqrt{3})\mathrm{R}30^\circ$ superstructure forms upon H$_2$S exposure \cite{chan_structure_1979,pielic_sulfur_2020}, but the more dense $\mathrm{c}(4\times 2)$ structure could only be obtained by S from thermal decompositon of FeS$_2$ in a Knudsen cell \cite{pielic_sulfur_2020}. However, a systematic and quantitative variation of S coverage was not performed up to now. Especially, intermediate structures involving domain walls that have been observed in closely related systems \cite{dennert_ordered_1992, yoon_leed_1998, pisarra_coverage_2018, muller_domain_1995} have not yet been found for S/Ir(111). Regarding intercalation, it has been qualitatively shown that S can penetrate beneath graphene islands, and that the process is enabled by edges or defects \cite{pielic_sulfur_2020}, which motivates our quantitative study here.

In this work, we systematically investigate S adsorption on Ir(111) as a function of sulfur pressure and deposition time using low-energy electron diffraction (LEED) and Auger electron spectroscopy (AES). By correlating the preparation conditions with the S coverage and resulting surface structure, we establish a quantitative calibration of the sulfur source, enabling the reproducible preparation of the $(\sqrt{3}\times\sqrt{3})\mathrm{R}30^\circ$, domain wall, and $\mathrm{c}(4\times 2)$ structural regimes using a single sulfur source. In particular, the intermediate domain-wall structures are identified and quantitatively analyzed by LEED, which has not been reported previously. Furthermore, we investigate S intercalation between graphene and Ir(111) and compare the resulting structures and required S exposures with those obtained on bare Ir(111).

\section{Methods}

The samples were synthesized and investigated \emph{in situ} in a Scienta Omicron variable-temperature UHV STM system (base pressure below $1.0\times10^{-10}\,\text{mbar}$), using molecular beam epitaxy (MBE), low-energy electron diffraction (LEED), and Auger electron spectroscopy (AES)(OCI Vacuum Microengineering). A clean and well-ordered Ir(111) surface was obtained by cycles of sputtering ($1.5\,\text{keV}$ $\text{Ar}^+$) at room temperature for $30\,\text{min}$ followed by flash annealing to $1500\,\text{K}$. The sample temperature was measured using a pyrometer (Impac IGA140, Advanced Energy).

A full monolayer of graphene was grown via a two-step process. First, temperature programmed growth was performed by exposing the sample to $45\,\text{L}$ of ethylene at room temperature followed by thermal decomposition at $1400\,\text{K}$. Subsequently, chemical vapor deposition was carried out by exposing the sample to $90\,\text{L}$ of ethylene at $1250\,\text{K}$ \cite{van_gastel_selecting_2009, coraux_growth_2009}. Ethylene was dosed through a stainless-steel tube with a diameter of approximately $1\,\text{cm}$, positioned $3\,\text{cm}$ from the sample at an angle of $20^\circ$. The cleanliness and structural quality of the substrate were verified by LEED and STM, showing sharp diffraction patterns and atomically clean graphene surfaces with the characteristic moiré structure.

Sulfur was supplied by a valved sulfur source (VSS, Dr. Eberl MBE-Komponenten) equipped with a cracker heated to $1250\,\text{K}$, providing reactive elemental sulfur over a widely tunable flux range. The S pressure $p_{\text{S}}$ in the UHV chamber was measured using an ion gauge and served as a proxy for the sulfur deposition rate $R$, which will be justified below. Sulfur was deposited onto the sample at an angle of $45^\circ$, with a distance of approximately $10\,\text{cm}$ between the sulfur source and the sample. The sample was at room temperature during deposition.

The electron beam energy $E_{\text{beam}}$ used for the LEED measurements is specified in the corresponding figure captions. For AES measurements, the modulation voltage $V_{\text{mod}}$ is additionally provided.

\section{Results and discussion}

\begin{figure*}[ht]
    \centering
    \includegraphics[width=0.8\textwidth]{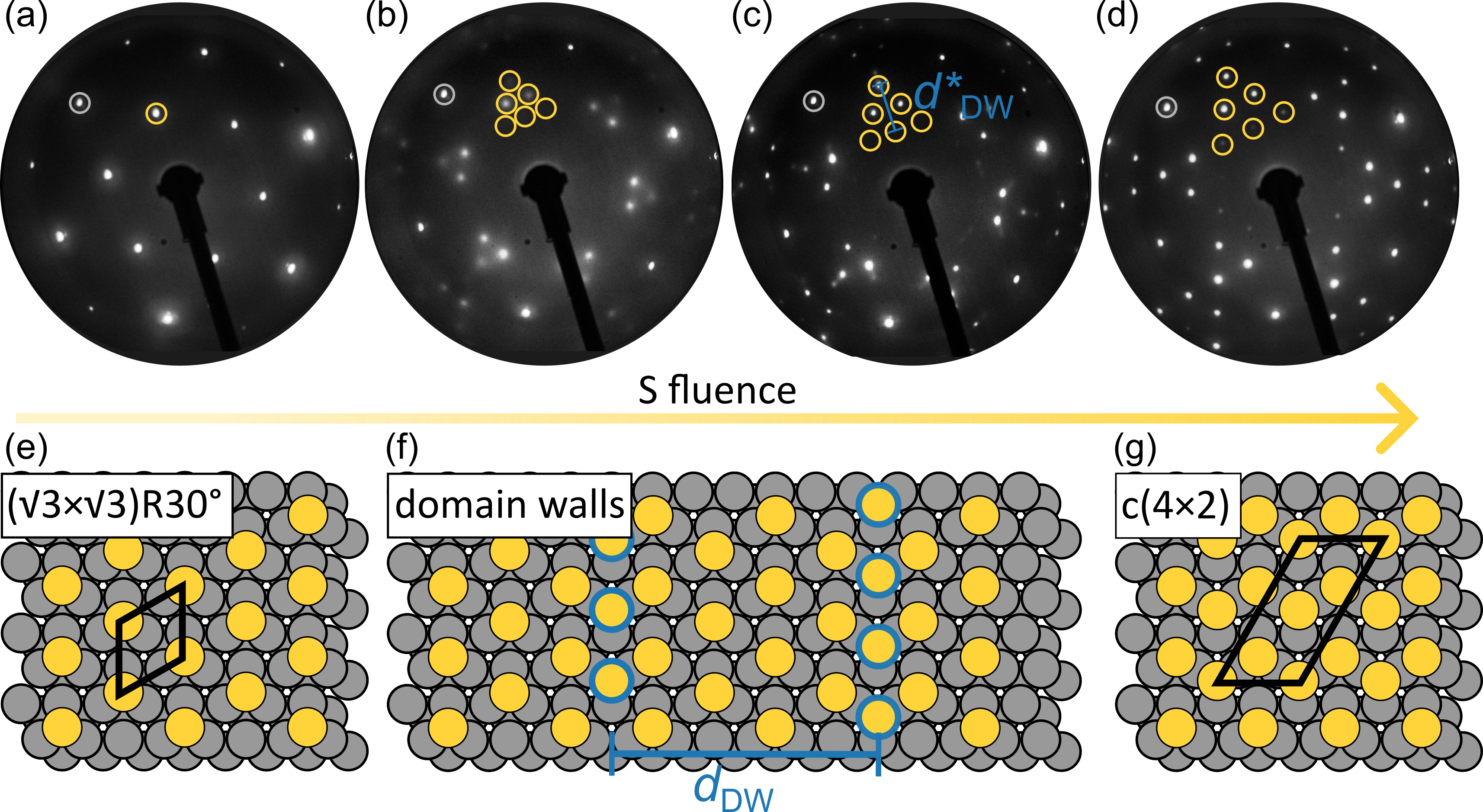}
  \caption{Evolution of S structures on Ir(111) with increasing S fluence. (a)-(d) LEED patterns with increasing fluence from left to right by exposure for $t=35$~s to (a) $p_{\mathrm{S}} = 1\times10^{-8}$~mbar, (b) $3\times10^{-8}$~mbar, (c) $5\times10^{-8}$~mbar, (d) $2\times10^{-7}$~mbar. Representative Ir(111) and S diffraction spots are marked by grey and yellow circles, respectively. (e)-(g) Structural models, Ir and S atoms are depicted in grey and yellow, respectively. Only the first two Ir layers are shown. Black rhomboids indicate unit cells. (a) Well-defined $(\sqrt{3}\times\sqrt{3})\mathrm{R}30^\circ$-S structure on Ir(111). (e) Structural model of a full $(\sqrt{3}\times\sqrt{3})\mathrm{R}30^\circ$-S layer on Ir(111). (b),(c) Domain wall phase with a large and small distance between adjacent domain walls, respectively. The domain-wall spacing in real space $d_{\text{DW}}$ can be determined from the separation of the corresponding diffraction spots in reciprocal space $d^*_{\mathrm{DW}}$, as indicated in (c). (f) Structural model of the domain wall phase. Atoms forming the domain walls are highlighted by blue outlines. (d) $\mathrm{c}(4\times 2)$-S structure on Ir(111). (g) Corresponding structural model of the $\mathrm{c}(4\times 2)$-S structure. LEED parameter: (a)-(d) $E_{\text{beam}}=73\,\text{eV}$.}
  \label{Fig_S_structures}
\end{figure*}

 Figure \ref{Fig_S_structures}(a)–(d) presents LEED patterns illustrating the evolution of S structures on Ir(111) with increasing S fluence. After deposition of a small amount of S, the diffraction spots in Figure \ref{Fig_S_structures}(a) reveal a well-defined $(\sqrt{3}\times\sqrt{3})\mathrm{R}30^\circ$ structure \cite{pielic_sulfur_2020}. The corresponding structural model and unit cell are shown in Figure \ref{Fig_S_structures}(e). This structure has a maximum coverage of $\Theta_{\mathrm{S}} = 0.33$~ML, where $\Theta_{\mathrm{S}} = 1$~ML is defined as the hypothetical limit of one sulfur atom per Ir surface atom. At much higher S fluence, we observe a $\mathrm{c}(4\times2)$ structure (Figure \ref{Fig_S_structures}(d)). The complex pattern is due to the presence of three rotationally equivalent domains, where the intensity of the spots varies due to significant differences in their structure factors \cite{pielic_sulfur_2020}. The corresponding structural model and unit cell are shown in Figure \ref{Fig_S_structures}(g), the maximum coverage is $\Theta_{\mathrm{S}} = 0.5$~ML. A further increase in S fluence does not induce any additional structural changes, suggesting that the surface has reached its saturation coverage and that no further S adsorption occurs under the applied preparation conditions. For intermediate fluences, we observe a gradual transition from $(\sqrt{3}\times\sqrt{3})\mathrm{R}30^\circ$ to  $\mathrm{c}(4\times2)$ (Figure \ref{Fig_S_structures}(b) and (c)): Each diffraction spot splits into six spots arranged in an equilateral-triangular pattern, although their intensities vary considerably. With increasing fluence, the splitting increases until the $\mathrm{c}(4\times2)$-pattern is obtained.

We attribute the splitting of the spots to the formation of an ordered pattern of dense walls between domains of the $(\sqrt{3}\times\sqrt{3})\mathrm{R}30^\circ$ structure that accommodate additional sulfur, as found for S/Ru(0001) \cite{dennert_ordered_1992, yoon_leed_1998, pisarra_coverage_2018, muller_domain_1995}. The corresponding structural model is shown in Figure \ref{Fig_S_structures}(f). Note that locally the domain walls have the same structure as the $\mathrm{c}(4\times2)$-phase. A sufficiently ordered stripe pattern of such domain walls leads to the splitting of the diffraction spot into a pair of spots separated by a distance inversely proportional to the periodicity $d_{\rm DW}$ in real space. The presence of three geometrically rotational equivalent orientation of the domain walls finally leads to the triangular splitting. In such a structure, strongly varying intensities of the spots are expected from kinematical calculations \cite{zeppenfeld_diffraction_1988}.\newline

\begin{figure}[htbp]
    \centering
    \includegraphics[width=0.94\textwidth]{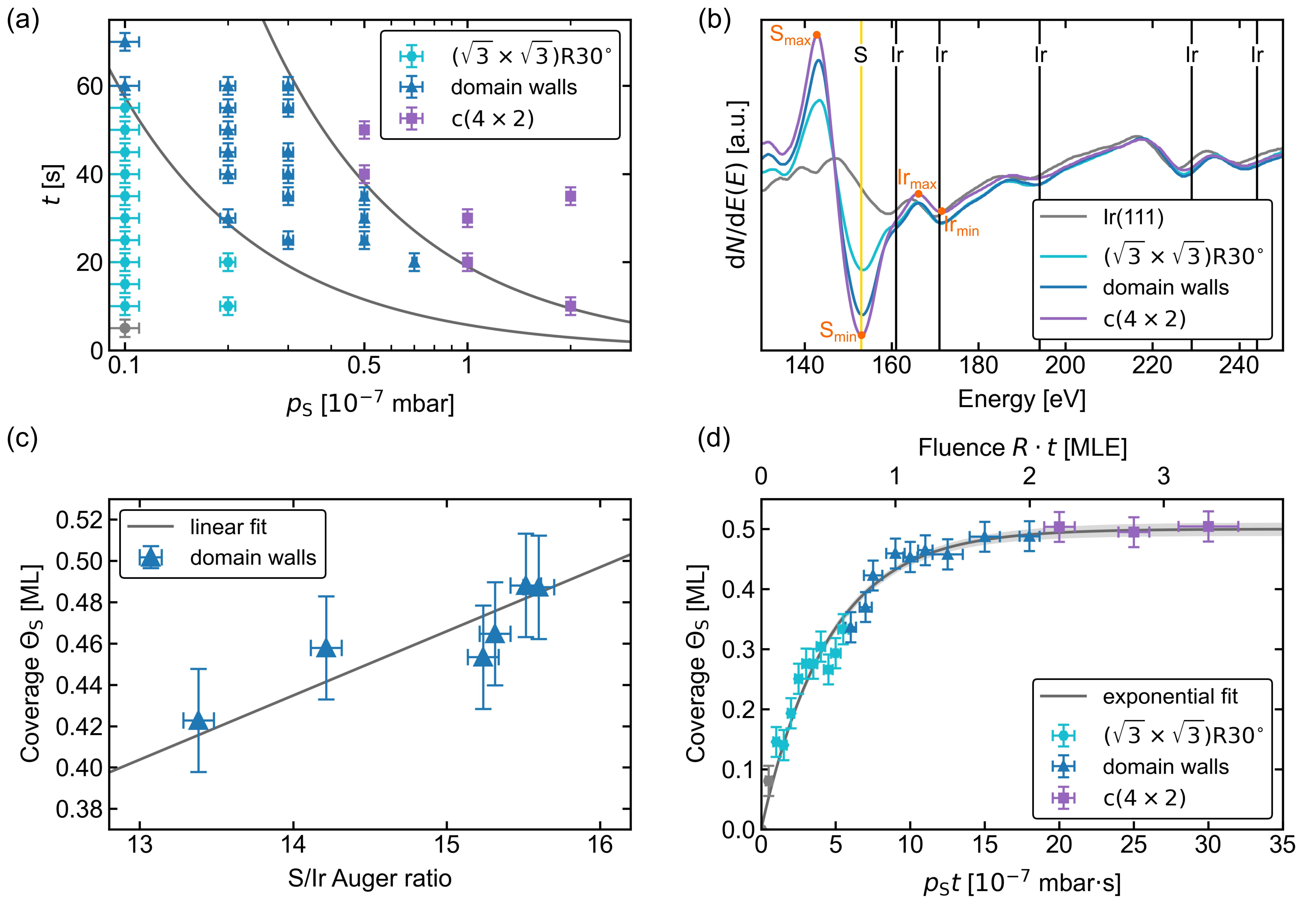}
  \caption{Correlation between preparation parameters and S coverage $\Theta_{\text{S}}$ on Ir(111). (a) Phase diagram as a function of sulfur pressure $p_{\text{S}}$ and deposition time $t$. The observed $(\sqrt{3}\times\sqrt{3})\mathrm{R}30^\circ$, domain wall phase, and $\mathrm{c}(4\times 2)$ structures, as determined by LEED, are indicated by cyan hexagons, blue triangles, and purple squares, respectively. Experimental uncertainties are indicated by error bars. For the grey dots no S related structure was observed. Grey lines serve as guides to the eye and indicate the boundaries between the different phases. (b) Representative Auger electron spectra of clean Ir(111) (grey), $(\sqrt{3}\times\sqrt{3})\mathrm{R}30^\circ$ (cyan), domain walls (blue), and $\mathrm{c}(4\times 2)$ (purple) structures. The vertical grey (yellow) lines indicate the characteristic Ir (S) Auger peaks. For the $\mathrm{c}(4\times 2)$ spectrum, the extrema used to determine the S and Ir peak-to-peak ratios are marked. (c) S coverage $\Theta_{\text{S}}$ as a function of the S/Ir Auger ratio for the domain walls structure. The coverages were determined from the domain wall spacing measured by LEED. The grey line represents a linear fit constrained to pass through the origin, which is used to calibrate $\Theta_{\text{S}}$ from the Auger ratios of all three structures. (d) S coverage $\Theta_{\text{S}}$, derived from the Auger ratio, as a function of the fluence parameter $p_{\text{S}}\cdot t$. The grey line represents a fit to the experimental data. The top axis  shows the fluence $R\cdot t = \alpha p_{\mathrm{S}}t$ , where $\alpha$ is the proportionality factor obtained from the exponential fit. AES parameter: (b) $E_{\text{beam}}=3000\,\text{eV}$, $V_{\text{mod}}=10\,\text{V}$. }
  \label{Fig_AES}
\end{figure}

We performed several preparations with varying preparation parameters, and the resulting structures are determined by LEED. Figure \ref{Fig_AES} (a) shows the resulting phase diagram as a function of sulfur pressure $p_{\text{S}}$ and deposition time $t$. At low S pressures and short deposition times, the $(\sqrt{3}\times\sqrt{3})\mathrm{R}30^\circ$ structure is observed. By increasing either the deposition time or the S pressure, domain walls form between the $(\sqrt{3}\times\sqrt{3})\mathrm{R}30^\circ$ domains. Upon further increasing the S pressure, the most dense $\mathrm{c}(4\times 2)$ structure is observed. Grey lines indicate the boundaries between the different structural regimes. The hyperbolic shape of these boundaries, corresponding to $p_{\mathrm{S}}\cdot t=\mathrm{const}$, indicates that the structural evolution is controlled by the total S fluence $R \cdot t$ (see below) characterized by $p_{\mathrm{S}}\cdot t$, rather than by the S pressure or deposition time individually. This allows us to use $p_{\mathrm{S}}\cdot t$ as a proxy for the fluence in the following. 

For a quantitative analysis, Auger electron spectra are also acquired for these samples and used to determine the S coverage \cite{dennert_ordered_1992, bonzel_adsorbate_1973, salmeron_leed-aes_1983, yu_surface_2009}. As usual, the Auger spectra are presented in differentiated form, $\mathrm{d}N/\mathrm{d}E(E)$, rather than as the direct electron energy distribution $N(E)$. Consequently, an Auger signal is detected as a maximum and a minimum in the differentiated spectrum, where individual spectral features may also appear as negative peaks. Conventionally, the Auger transition energy is assigned to the position of the minimum. The peak-to-peak amplitude, defined as the difference between the corresponding maximum and minimum, is used as a practical measure of the Auger signal intensity.  Representative spectra are depicted in Figure \ref{Fig_AES}(b). The spectrum of bare Ir(111) is shown in grey. The characteristic Ir Auger peaks are indicated by vertical lines at $E_{\mathrm{AES,Ir}} = 162, 171, 194, 229,$ and $244\,\text{eV}$ \cite{childs_handbook_1995}. Pronounced minima are observed around these energies. The spectra after S deposition are shown in cyan, blue, and purple for the $(\sqrt{3}\times\sqrt{3})\mathrm{R}30^\circ$, domain wall, and $\mathrm{c}(4\times 2)$ structures, respectively. The spectra largely follow that of bare Ir(111), except for an additional peak at $E_{\mathrm{AES,S}} = 152\,\text{eV}$, which is attributed to a characteristic S Auger transition \cite{childs_handbook_1995}. The intensity of the S Auger peak increases with increasing S coverage. Accordingly, the $(\sqrt{3}\times\sqrt{3})\mathrm{R}30^\circ$ structure exhibits the lowest S peak intensity, followed by the domain wall structure, while the $\mathrm{c}(4\times 2)$ structure shows the highest intensity. For a quantitative analysis of the Auger spectra, the peak-to-peak intensities of the S Auger feature at $E_{\mathrm{AES,S}} = 152\,\text{eV}$ and the Ir Auger feature at $E_{\mathrm{AES,Ir}} = 171\,\text{eV}$ are determined. The S/Ir peak-to-peak intensity ratio is calculated as

\begin{align*}
\frac{\mathrm{S}}{\mathrm{Ir}}=\frac{\mathrm{S}_{\mathrm{max}}-\mathrm{S}_{\mathrm{min}}}{\mathrm{Ir}_{\mathrm{max}}-\mathrm{Ir}_{\mathrm{min}}},
\end{align*}

where $\mathrm{S}_{\mathrm{max}}$ ($\mathrm{Ir}_{\mathrm{max}}$) and $\mathrm{S}_{\mathrm{min}}$ ($\mathrm{Ir}_{\mathrm{min}}$) denote the maximum and minimum signals of the corresponding S (Ir) Auger feature, respectively. In Figure \ref{Fig_AES}(b), these positions are indicated for the $\mathrm{c}(4\times 2)$ phase as a representative example. The Ir Auger feature at $E_{\mathrm{AES,Ir}} = 171\,\text{eV}$ was selected because it provides a well-defined peak-to-peak signal, allowing its intensity to be determined reliably. 

The S/Ir Auger ratios determined for each spectrum in principle allow us to quantitatively determine the S coverage as a function of the combined experimental fluence parameter $p_{\mathrm{S}}\cdot t$, which accounts for both the sulfur pressure and the deposition time. This necessitates an independent calibration, which is provided by the domain wall phase, for which the S coverage can be determined from the LEED pattern by measuring the distance $d^*_{\text{DW}}$ between diffraction spots associated with the same rotational domain, as indicated in Figure \ref{Fig_S_structures}(c). Here, to identify the weak diffraction spots, the image contrast was enhanced, and their positions were manually determined from intensity line profiles. Following Dennert et al. \cite{dennert_ordered_1992}, the real space distance between the domain walls $d_{\mathrm{DW}}$ was calculated according to

\begin{align*}
d_{\mathrm{DW}}=a\cos{30^\circ}\frac{a^*}{d^*_{\mathrm{DW}}}    
\end{align*}
 
where $a=0.2715\,\text{nm}$ \cite{eckerlin_group_1971} is the surface lattice constant of  Ir(111) and $a^*$ is the corresponding lattice constant in reciprocal space. The S coverage of each domain wall structure can be calculated from the domain wall spacing according to

\begin{align*}
\Theta_{\mathrm{S}}=\frac{1}{3}\left(\frac{a}{d_{\mathrm{DW}}}+1\right),
\end{align*}

These coverages were correlated with the corresponding S/Ir Auger ratios, as shown in Figure \ref{Fig_AES}(c). A linear fit was used to establish a calibration function. This function was subsequently used to convert the measured Auger ratios into S coverages for all preparation conditions.

The dependence of the S coverage on the experimental fluence parameter $p_{\mathrm{S}}\cdot t$ is shown in Figure \ref{Fig_AES}(d). The coverage increases with increasing exposure and approaches saturation in the $\mathrm{c}(4\times 2)$ regime.
We use modified Langmuir adsorption kinetics where we assume a sticking coefficient of sulfur on Ir(111) of one due to the strong binding of sulfur to Ir(111) found in DFT calculations \cite{bernard_rodriguez_adsorption_2018}. We further assume a saturation coverage $\Theta_{\rm sat}$ that can be different from 1~ML, and a deposition rate that is proportional to the experimental parameter of background pressure, so $R = \alpha p_{\rm S}$, leading to 

\begin{align*}
\Theta_{\mathrm{S}} (t) = \Theta_{\mathrm{sat}}\left(1-e^{-\frac{\alpha p_{\rm S} t}{\Theta_{\mathrm{sat}}}}\right).
\end{align*}

For the experimentally determined coverages, the fit parameters are obtained as $\Theta_{\mathrm{sat}} = 0.50 \pm 0.02$ and $\alpha = (0.111 \pm 0.005)\cdot 10^7\,\mathrm{ML}\cdot\mathrm{mbar}^{-1}\mathrm{s}^{-1}$. The obtained saturation coverage $\Theta_{\mathrm{sat}}$ is consistent with the coverage of the $\mathrm{c}(4\times 2)$ structure. The fact that we find a well-defined value for the proportionality factor $\alpha$ indicates that the sulfur background pressure $p_{\rm S}$ is a reliable indicator of the deposition rate $R$. This allows us to provide the fluence $R\cdot t = \alpha \cdot p_{\mathrm{S}}t$ in MLE (monolayer equivalent) as an independent parameter (top axis in Figure \ref{Fig_AES}(d)), facilitating comparison with other experimental systems.\newline

To summarize: At low S coverages, we expect the nucleation and subsequent growth of $(\sqrt{3}\times\sqrt{3})\mathrm{R}30^\circ$ islands. These eventually coalesce to form a complete $(\sqrt{3}\times\sqrt{3})\mathrm{R}30^\circ$ layer at $\Theta_{\mathrm{S}}=0.33\,\mathrm{ML}$ (compare Figure \ref{Fig_S_structures}(a),(e)). Upon further S adsorption, additional S atoms cannot be accommodated within the $(\sqrt{3}\times\sqrt{3})\mathrm{R}30^\circ$ lattice. Instead, they are incorporated into domain-wall structures separating locally $(\sqrt{3}\times\sqrt{3})\mathrm{R}30^\circ$ regions, as depicted in Figure \ref{Fig_S_structures}(f). A similar mechanism has been observed for S adsorption on Ru(0001), where additional S atoms above the completed $(\sqrt{3}\times\sqrt{3})\mathrm{R}30^\circ$ phase induce the formation of S-rich domain walls \cite{dennert_ordered_1992, muller_domain_1995}. With increasing S coverage, the density of these domain walls increases, providing a continuous structural pathway toward the $\mathrm{c}(4\times 2)$ structure. At $\Theta_{\mathrm{S}}=0.5\,\mathrm{ML}$, the transformation is complete and the surface is covered by the $\mathrm{c}(4\times 2)$ phase. The saturation of the S coverage indicates that no additional S atoms can be adsorbed on the surface.
These results demonstrate that the same sulfur source provides access to all three structural regimes, from the $(\sqrt{3}\times\sqrt{3})\mathrm{R}30^\circ$ structure via the domain wall phase to the $\mathrm{c}(4\times 2)$ structure, simply by adjusting the sulfur pressure and deposition time.

\begin{figure*}[ht]
    \centering
    \includegraphics[width=\textwidth]{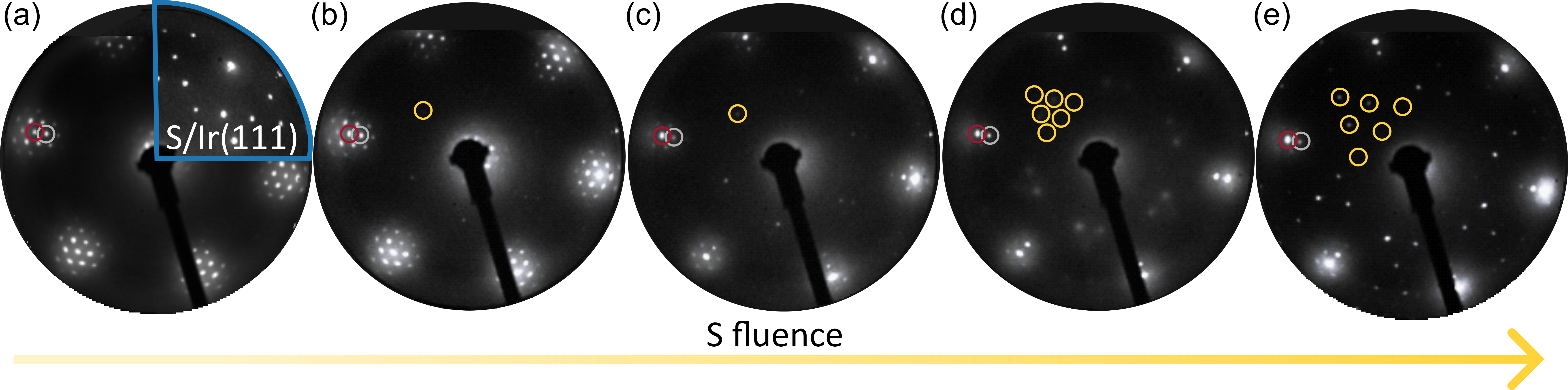}
  \caption{Evolution of S structures intercalated between gr and Ir(111) as observed by LEED, with increasing S fluence from left to right. (a)-(e) Representative Ir(111), gr, and S diffraction spots are marked by grey, red, and yellow circles, respectively. (a) LEED pattern of gr/Ir(111). No S related diffraction spots are visible on the gr covered surface, although for the same amount of S the $\mathrm{c}(4\times 2)$-S structure is observed for the gr free Ir(111) substrate, as indicated in the upper-right part of the LEED pattern. (b),(c) $(\sqrt{3}\times\sqrt{3})\mathrm{R}30^\circ$-S structure intercalated between gr and Ir(111). In (b), only a small fraction of the gr is intercalated, as the gr/Ir(111) moiré pattern remains undisturbed. In (c), most of the satellite spots associated with the gr/Ir(111) moiré vanish, indicating a disruption of the moiré structure due to S intercalation. (d) Domain wall phase intercalated between gr and Ir(111). (e) $\mathrm{c}(4\times 2)$-S structure intercalated between gr and Ir(111). LEED parameter: (a)-(e) $E_{\text{beam}}=73\,\text{eV}$.}
  \label{Fig_gr_S_structures}
\end{figure*}

The interaction of deposited S with gr/Ir(111) is of particular interest given the widespread use of gr/Ir(111) as a substrate for complex 2D materials, and the potential of S intercalation to modify the graphene–substrate interaction and dope graphene \cite{pielic_sulfur_2020, pielic_probing_2024}. As a starting point, one ML of graphene is prepared on Ir(111) (see Methods), followed by S deposition. The corresponding preparation parameters are summarized in Table \ref{tab_gr_S_structures}. The resulting structures are investigated by LEED, with the corresponding LEED patterns shown in Figure \ref{Fig_gr_S_structures}. For (a), the preparation parameters are chosen such that they correspond to the formation of the most dense $\mathrm{c}(4\times 2)$ structure on bare Ir(111). However, no S related diffraction spots are observed on gr/Ir(111), and the LEED pattern only exhibits the graphene, Ir(111), and moiré diffraction spots. The fact that the LEED pattern is indistinguishable for pristine gr/Ir(111) strongly indicates that S does not adsorb on top of graphene at room temperature, which has to be taken into account for the development of preparation processes of sulfides. To observe the $(\sqrt{3}\times\sqrt{3})\mathrm{R}30^\circ$ S structure, the fluence parameter $p_\mathrm{S}\cdot t$ has to be increased by approximately a factor of 100. This structure is shown in Figure \ref{Fig_gr_S_structures}(b). Here, only a small fraction of the graphene is intercalated with S, as indicated by the largely undisturbed moiré pattern. These moiré diffraction spots are weakened upon intercalation due to the partial decoupling of graphene from the substrate \cite{granas_oxygen_2012}. Thus, their intensity can serve as a qualitative indicator of the degree of intercalation. Upon further increasing the S fluence, the $(\sqrt{3}\times\sqrt{3})\mathrm{R}30^\circ$ S structure extends across the entire sample, indicating more extensive S intercalation and resulting in a reduced intensity of the moiré diffraction spots, as shown in Figure \ref{Fig_gr_S_structures} (c), which is in agreement with earlier studies \cite{pielic_sulfur_2020}. At even higher S fluences, the same structural evolution as on bare Ir(111) is observed beneath the graphene, with the formation of the domain wall and $\mathrm{c}(4\times 2)$ structures, as shown in Figure \ref{Fig_gr_S_structures}(d) and (e), respectively. However, approximately $10^4$ times more S is required to obtain the same structure beneath graphene, demonstrating that graphene acts as an effective barrier against S intercalation. Previous studies by Pielić et al. \cite{pielic_sulfur_2020} demonstrated that S intercalation occurs more efficiently for partially graphene-covered surfaces, where isolated graphene islands provide accessible edges. In this system, intercalation was observed at S fluences comparable to those required to form the $\mathrm{c}(4\times 2)$ structure on the exposed Ir(111) surface. The contrast to the present results for a full layer shows that high-quality graphene can efficiently protect a surface even against reactive adsorbates as S.

\begin{table}[ht]
    \centering
    \caption{Preparation parameters and the resulting S structures intercalated between gr and Ir(111). The relative error in the fluence parameter $R \cdot t$ is 20\%.}
    \label{tab_gr_S_structures}
    
    \begin{tabular}{crrrc}
        \toprule
        Figure & $p_{\mathrm{S}}$ [\si{\milli\bar}] & $t$ [\si{\second}] & Fluence $R \cdot t$ [MLE]& Structure \\
        \midrule
        2(a) & $1\times10^{-7}$ & 30 & $3.3 \times 10^0$ & - \\
        2(b) & $1\times10^{-6}$ & 300  & $3.3 \times 10^2$ & $(\sqrt{3}\times\sqrt{3})\mathrm{R}30^\circ$ \\
        2(c) & $5\times10^{-6}$ & 600  & $3.3 \times 10^3$ &$(\sqrt{3}\times\sqrt{3})\mathrm{R}30^\circ$ \\
        2(d) & $1\times10^{-5}$ & 1200  & $1.3 \times 10^4$ & domain walls \\
        2(e) & $3\times10^{-5}$ & 2400 & $8.0 \times 10^4$ & $\mathrm{c}(4\times 2)$ \\
        \bottomrule
    \end{tabular}
\end{table}

\section{Conclusion}

In this work, we systematically investigated the adsorption of sulfur on Ir(111) as a function of sulfur pressure $p_{\text{S}}$ and deposition time $t$ using LEED. By correlating the preparation parameters with the S coverage using AES, we established a quantitative calibration of the sulfur source. This calibration enables the reproducible preparation of the $(\sqrt{3}\times\sqrt{3})\mathrm{R}30^\circ$, domain wall, and $\mathrm{c}(4\times 2)$ structural regimes using a single sulfur source. With increasing S coverage, the $(\sqrt{3}\times\sqrt{3})\mathrm{R}30^\circ$ structure transforms into the more dense $\mathrm{c}(4\times 2)$ structure through the formation of domain walls. In LEED, these domain walls give rise to a splitting of the $(\sqrt{3}\times\sqrt{3})\mathrm{R}30^\circ$ diffraction spots, allowing the quantitative analysis of the domain wall structure.
Furthermore, S intercalation between graphene and Ir(111) was investigated. The S structures observed on bare Ir(111) can also be formed beneath graphene. However, an approximately $10^4$-fold higher S exposure is required to obtain comparable structures, demonstrating the strong influence of the graphene layer on the intercalation process. Once intercalated, the structural evolution of S resembles that observed on bare Ir(111).
Overall, the established relationship between sulfur pressure $p_{\text{S}}$, deposition time $t$, S coverage $\Theta_{\text{S}}$, and surface structure provides a practical basis for the controlled and reproducible preparation of S-containing structures on Ir(111). In particular, the ability to access different S phases using a single sulfur source and to extend this control to S intercalation beneath graphene is relevant for the preparation of more complex 2D materials.

\section{Acknowledgements}
We acknowledge funding through the German Research Foundation (DFG) through project BU 2197/10-1. We thank D. Rybakowski for technical support.

\printbibliography

@article{van_efferen_metal-insulator_2022,
	title = {Metal-insulator transition in monolayer {MoS}$_{\textrm{2}}$ via contactless chemical doping},
	volume = {9},
	issn = {2053-1583},
	url = {https://iopscience.iop.org/article/10.1088/2053-1583/ac5d0f},
	doi = {10.1088/2053-1583/ac5d0f},
	language = {en},
	number = {2},
	urldate = {2026-11-18},
	journal = {2D Mater.},
	author = {Van Efferen, Camiel and Murray, Clifford and Fischer, Jeison and Busse, Carsten and Komsa, Hannu-Pekka and Michely, Thomas and Jolie, Wouter},
	month = apr,
	year = {2022},
	pages = {025026},
}

@article{silva_lifting_2019,
	title = {Lifting {Epitaxial} {Graphene} by {Intercalation} of {Alkali} {Metals}},
	volume = {123},
	copyright = {https://doi.org/10.15223/policy-029},
	issn = {1932-7447, 1932-7455},
	url = {https://pubs.acs.org/doi/10.1021/acs.jpcc.9b02442},
	doi = {10.1021/acs.jpcc.9b02442},
	language = {en},
	number = {22},
	urldate = {2026-11-18},
	journal = {J. Phys. Chem. C},
	author = {Silva, Caio C. and Cai, Jiaqi and Jolie, Wouter and Dombrowski, Daniela and Farwick Zum Hagen, Ferdinand H. and Martínez-Galera, Antonio J. and Schlueter, Christoph and Lee, Tien-Lin and Busse, Carsten},
	month = jun,
	year = {2019},
	pages = {13712--13719},
}

@article{varykhalov_ir111_2012,
	title = {Ir(111) {Surface} {State} with {Giant} {Rashba} {Splitting} {Persists} under {Graphene} in {Air}},
	volume = {108},
	copyright = {http://link.aps.org/licenses/aps-default-license},
	issn = {0031-9007, 1079-7114},
	url = {https://link.aps.org/doi/10.1103/PhysRevLett.108.066804},
	doi = {10.1103/PhysRevLett.108.066804},
	language = {en},
	number = {6},
	urldate = {2026-11-18},
	journal = {Phys. Rev. Lett.},
	author = {Varykhalov, A. and Marchenko, D. and Scholz, M. R. and Rienks, E. D. L. and Kim, T. K. and Bihlmayer, G. and Sánchez-Barriga, J. and Rader, O.},
	month = feb,
	year = {2012},
	pages = {066804},
}

@article{petrovic_mechanism_2013,
	title = {The mechanism of caesium intercalation of graphene},
	volume = {4},
	issn = {2041-1723},
	url = {https://www.nature.com/articles/ncomms3772},
	doi = {10.1038/ncomms3772},
	language = {en},
	number = {1},
	urldate = {2026-11-18},
	journal = {Nat. Commun.},
	author = {Petrović, M. and Šrut Rakić, I. and Runte, S. and Busse, C. and Sadowski, J. T. and Lazić, P. and Pletikosić, I. and Pan, Z.-H. and Milun, M. and Pervan, P. and Atodiresei, N. and Brako, R. and Šokčević, D. and Valla, T. and Michely, T. and Kralj, M.},
	month = nov,
	year = {2013},
	pages = {2772},
}

@article{van_efferen_2d_2024,
	title = {{2D} {Vanadium} {Sulfides}: {Synthesis}, {Atomic} {Structure} {Engineering}, and {Charge} {Density} {Waves}},
	volume = {18},
	copyright = {https://creativecommons.org/licenses/by-nc-nd/4.0/},
	issn = {1936-0851, 1936-086X},
	shorttitle = {{2D} {Vanadium} {Sulfides}},
	url = {https://pubs.acs.org/doi/10.1021/acsnano.3c05907},
	doi = {10.1021/acsnano.3c05907},
	language = {en},
	number = {22},
	urldate = {2026-11-18},
	journal = {ACS Nano},
	author = {Van Efferen, Camiel and Hall, Joshua and Atodiresei, Nicolae and Boix, Virginia and Safeer, Affan and Wekking, Tobias and Vinogradov, Nikolay A. and Preobrajenski, Alexei B. and Knudsen, Jan and Fischer, Jeison and Jolie, Wouter and Michely, Thomas},
	month = jun,
	year = {2024},
	pages = {14161--14175},
}

@article{knispel_engineering_2025,
	title = {Engineering {2D} {Materials} from {Single}-{Layer} {NbS}$_{\textrm{2}}$},
	volume = {21},
	issn = {1613-6810, 1613-6829},
	url = {https://onlinelibrary.wiley.com/doi/10.1002/smll.202408044},
	doi = {10.1002/smll.202408044},
	language = {en},
	number = {3},
	urldate = {2026-11-18},
	journal = {Small},
	author = {Knispel, Timo and Mohrenstecher, Daniela and Speckmann, Carsten and Safeer, Affan and Van Efferen, Camiel and Boix, Virgínia and Grüneis, Alexander and Jolie, Wouter and Preobrajenski, Alexei and Knudsen, Jan and Atodiresei, Nicolae and Michely, Thomas and Fischer, Jeison},
	month = jan,
	year = {2025},
	pages = {2408044},
}

@article{kim_toward_2011,
	title = {Toward the {Growth} of an {Aligned} {Single}-{Layer} {MoS}$_{\textrm{2}}$ {Film}},
	volume = {27},
	issn = {0743-7463, 1520-5827},
	url = {https://pubs.acs.org/doi/10.1021/la201878f},
	doi = {10.1021/la201878f},
	language = {en},
	number = {18},
	urldate = {2026-11-18},
	journal = {Langmuir},
	author = {Kim, Daeho and Sun, Dezheng and Lu, Wenhao and Cheng, Zhihai and Zhu, Yeming and Le, Duy and Rahman, Talat S. and Bartels, Ludwig},
	month = sep,
	year = {2011},
	pages = {11650--11653},
}

@article{bignardi_anisotropic_2021,
	title = {Anisotropic strain in epitaxial single-layer molybdenum disulfide on {Ag}(110)},
	volume = {13},
	issn = {2040-3364, 2040-3372},
	url = {https://pubs.rsc.org/nr/article/13/44/18789-18798/736962},
	doi = {10.1039/D1NR05584D},
	language = {en},
	number = {44},
	urldate = {2026-11-18},
	journal = {Nanoscale},
	author = {Bignardi, Luca and Mahatha, Sanjoy K. and Lizzit, Daniel and Bana, Harsh and Travaglia, Elisabetta and Lacovig, Paolo and Sanders, Charlotte and Baraldi, Alessandro and Hofmann, Philip and Lizzit, Silvano},
	year = {2021},
	pages = {18789--18798},
}

@article{tumino_hydrophilic_2021,
	title = {Hydrophilic {Character} of {Single}-{Layer} {MoS}$_{\textrm{2}}$ {Grown} on {Ag}(111)},
	volume = {125},
	copyright = {https://creativecommons.org/licenses/by/4.0/},
	issn = {1932-7447, 1932-7455},
	url = {https://pubs.acs.org/doi/10.1021/acs.jpcc.1c01768},
	doi = {10.1021/acs.jpcc.1c01768},
	language = {en},
	number = {17},
	urldate = {2026-11-18},
	journal = {J. Phys. Chem. C},
	author = {Tumino, Francesco and Grazianetti, Carlo and Martella, Christian and Ruggeri, Marina and Russo, Valeria and Li Bassi, Andrea and Molle, Alessandro and Casari, Carlo S.},
	month = may,
	year = {2021},
	pages = {9479--9485},
}

@article{mehlich_dislocation-free_2024,
	title = {Dislocation-free two-dimensional concentric lateral heterostructures: {MoS}$_{\textrm{2}}$ -- {TaS}$_{\textrm{2}}$ /{Au}(111)},
	volume = {11},
	issn = {2053-1583},
	shorttitle = {Dislocation-free two-dimensional concentric lateral heterostructures},
	url = {https://iopscience.iop.org/article/10.1088/2053-1583/ad5737},
	doi = {10.1088/2053-1583/ad5737},
	language = {en},
	number = {3},
	urldate = {2026-11-18},
	journal = {2D Mater.},
	author = {Mehlich, Kai and Ghorbani-Asl, Mahdi and Sahm, Daniel and Chagas, Thais and Weber, Daniel and Grover, Catherine and Dombrowski, Daniela and Krasheninnikov, Arkady V and Busse, Carsten},
	month = jul,
	year = {2024},
	pages = {035035},
}

@article{silva_structure_2021,
	title = {Structure of monolayer 2 {H} - {TaS} 2 on {Au}(111)},
	volume = {104},
	issn = {2469-9950, 2469-9969},
	url = {https://link.aps.org/doi/10.1103/PhysRevB.104.205414},
	doi = {10.1103/PhysRevB.104.205414},
	language = {en},
	number = {20},
	urldate = {2026-11-18},
	journal = {Phys. Rev. B},
	author = {Silva, Caio C. and Dombrowski, Daniela and Samad, Abdus and Cai, Jiaqi and Jolie, Wouter and Hall, Joshua and Ryan, Paul T. P. and Thakur, Pardeep K. and Duncan, David A. and Lee, Tien-Lin and Schwingenschlögl, Udo and Busse, Carsten},
	month = nov,
	year = {2021},
	pages = {205414},
}

@article{sanders_crystalline_2016,
	title = {Crystalline and electronic structure of single-layer {TaS} 2},
	volume = {94},
	copyright = {http://link.aps.org/licenses/aps-default-license},
	issn = {2469-9950, 2469-9969},
	url = {https://link.aps.org/doi/10.1103/PhysRevB.94.081404},
	doi = {10.1103/PhysRevB.94.081404},
	language = {en},
	number = {8},
	urldate = {2026-11-18},
	journal = {Phys. Rev. B},
	author = {Sanders, Charlotte E. and Dendzik, Maciej and Ngankeu, Arlette S. and Eich, Andreas and Bruix, Albert and Bianchi, Marco and Miwa, Jill A. and Hammer, Bjørk and Khajetoorians, Alexander A. and Hofmann, Philip},
	month = aug,
	year = {2016},
	pages = {081404},
}

@article{dendzik_growth_2015,
	title = {Growth and electronic structure of epitaxial single-layer {WS} 2 on {Au}(111)},
	volume = {92},
	copyright = {http://link.aps.org/licenses/aps-default-license},
	issn = {1098-0121, 1550-235X},
	url = {https://link.aps.org/doi/10.1103/PhysRevB.92.245442},
	doi = {10.1103/PhysRevB.92.245442},
	language = {en},
	number = {24},
	urldate = {2026-11-18},
	journal = {Phys. Rev. B},
	author = {Dendzik, Maciej and Michiardi, Matteo and Sanders, Charlotte and Bianchi, Marco and Miwa, Jill A. and Grønborg, Signe S. and Lauritsen, Jeppe V. and Bruix, Albert and Hammer, Bjørk and Hofmann, Philip},
	month = dec,
	year = {2015},
	pages = {245442},
}

@article{silva_spatial_2022,
	title = {Spatial variation of geometry, binding, and electronic properties in the moiré superstructure of {MoS}$_{\textrm{2}}$ on {Au}(111)},
	volume = {9},
	issn = {2053-1583},
	url = {https://iopscience.iop.org/article/10.1088/2053-1583/ac4958},
	doi = {10.1088/2053-1583/ac4958},
	language = {en},
	number = {2},
	urldate = {2026-11-18},
	journal = {2D Mater.},
	author = {Silva, Caio C and Dombrowski, Daniela and Atodiresei, Nicolae and Jolie, Wouter and Farwick Zum Hagen, Ferdinand and Cai, Jiaqi and Ryan, Paul T P and Thakur, Pardeep K and Caciuc, Vasile and Blügel, Stefan and Duncan, David A and Michely, Thomas and Lee, Tien-Lin and Busse, Carsten},
	month = apr,
	year = {2022},
	pages = {025003},
}

@article{gronborg_synthesis_2015,
	title = {Synthesis of {Epitaxial} {Single}-{Layer} {MoS}$_2$ on {Au}(111)},
	volume = {31},
	issn = {0743-7463, 1520-5827},
	url = {http://arxiv.org/abs/1509.06864},
	doi = {10.1021/acs.langmuir.5b02533},
	language = {en},
	number = {35},
	urldate = {2026-11-18},
	journal = {Langmuir},
	author = {Grønborg, Signe S. and Ulstrup, Søren and Bianchi, Marco and Dendzik, Maciej and Sanders, Charlotte E. and Lauritsen, Jeppe V. and Hofmann, Philip and Miwa, Jill A.},
	month = sep,
	year = {2015},
	note = {arXiv:1509.06864 [cond-mat.mtrl-sci]},
	pages = {9700--9706},
}

@article{bartholomew_mechanisms_2001,
	title = {Mechanisms of catalyst deactivation},
	volume = {212},
	copyright = {https://www.elsevier.com/tdm/userlicense/1.0/},
	issn = {0926860X},
	url = {https://linkinghub.elsevier.com/retrieve/pii/S0926860X00008437},
	doi = {10.1016/S0926-860X(00)00843-7},
	language = {en},
	number = {1-2},
	urldate = {2026-11-18},
	journal = {Appl. Catal. A Gen.},
	author = {Bartholomew, Calvin H},
	month = apr,
	year = {2001},
	pages = {17--60},
}

@article{helveg_atomic-scale_2000,
	title = {Atomic-{Scale} {Structure} of {Single}-{Layer} {MoS} 2 {Nanoclusters}},
	volume = {84},
	copyright = {http://link.aps.org/licenses/aps-default-license},
	issn = {0031-9007, 1079-7114},
	url = {https://link.aps.org/doi/10.1103/PhysRevLett.84.951},
	doi = {10.1103/PhysRevLett.84.951},
	language = {en},
	number = {5},
	urldate = {2026-11-17},
	journal = {Phys. Rev. Lett.},
	author = {Helveg, S. and Lauritsen, J. V. and Lægsgaard, E. and Stensgaard, I. and Nørskov, J. K. and Clausen, B. S. and Topsøe, H. and Besenbacher, F.},
	month = jan,
	year = {2000},
	pages = {951--954},
}

@article{lustemberg_spontaneously_2008,
	title = {Spontaneously {Formed} {Sulfur} {Adlayers} on {Gold} in {Electrolyte} {Solutions}: {Adsorbed} {Sulfur} or {Gold} {Sulfide}?},
	volume = {112},
	issn = {1932-7447, 1932-7455},
	shorttitle = {Spontaneously {Formed} {Sulfur} {Adlayers} on {Gold} in {Electrolyte} {Solutions}},
	url = {https://pubs.acs.org/doi/10.1021/jp8029055},
	doi = {10.1021/jp8029055},
	language = {en},
	number = {30},
	urldate = {2026-11-17},
	journal = {J. Phys. Chem. C},
	author = {Lustemberg, P. G. and Vericat, C. and Benitez, G. A. and Vela, M. E. and Tognalli, N. and Fainstein, A. and Martiarena, M. L. and Salvarezza, R. C.},
	month = jul,
	year = {2008},
	pages = {11394--11402},
}

@article{biener_sulfur-induced_2007,
	title = {Sulfur-induced mobilization of {Au} surface atoms on {Au}(111) studied by real-time {STM}},
	volume = {601},
	copyright = {https://www.elsevier.com/tdm/userlicense/1.0/},
	issn = {00396028},
	url = {https://linkinghub.elsevier.com/retrieve/pii/S0039602807000428},
	doi = {10.1016/j.susc.2007.01.041},
	language = {en},
	number = {7},
	urldate = {2026-11-17},
	journal = {Surf. Sci.},
	author = {Biener, Monika M. and Biener, Juergen and Friend, Cynthia M.},
	month = apr,
	year = {2007},
	pages = {1659--1667},
}

@article{mcguirk_au111_2013,
	title = {Au(111) surface structures induced by adsorption: {LEED} {I}({E}) analysis of (1 {$\times$} 1) and (5 {$\times$} 5) {Au}(111)--{S} phases},
	volume = {610},
	issn = {00396028},
	shorttitle = {Au(111) surface structures induced by adsorption},
	url = {https://linkinghub.elsevier.com/retrieve/pii/S0039602813000095},
	doi = {10.1016/j.susc.2013.01.004},
	language = {en},
	urldate = {2026-11-17},
	journal = {Surf. Sci.},
	author = {McGuirk, G.M. and Shin, H. and Caragiu, M. and Ash, S. and Bandyopadhyay, P.K. and Prince, R.H. and Diehl, R.D.},
	month = apr,
	year = {2013},
	pages = {42--47},
}

@article{yu_structure_2007,
	title = {The {Structure} of {Atomic} {Sulfur} {Phases} on {Au}(111)},
	volume = {111},
	issn = {1932-7447, 1932-7455},
	url = {https://pubs.acs.org/doi/10.1021/jp072088%2B},
	doi = {10.1021/jp072088+},
	language = {en},
	number = {29},
	urldate = {2026-11-17},
	journal = {J. Phys. Chem. C},
	author = {Yu, Miao and Ascolani, H. and Zampieri, G. and Woodruff, D. P. and Satterley, C. J. and Jones, Robert G. and Dhanak, V. R.},
	month = jul,
	year = {2007},
	pages = {10904--10914},
}

@article{chagas_nucleation_2023,
    title   = {Nucleation Stage for the Oriented Growth of Tantalum Sulfide Monolayers on Au(111)},
    author  = {Chagas, Thais and Mehlich, Kai and Samad, Abdus and Grover, Catherine and Dombrowski, Daniela and Cai, Jiaqi and Schwingenschlögl, Udo and Busse, Carsten},
    journal = {J. Phys. Chem. C},
    year    = {2023},
    doi     = {10.1021/acs.jpcc.3c00234},
    url     = {https://doi.org/10.1021/acs.jpcc.3c00234}
}

@article{shigekawa_dichotomy_2019,
  title   = {Dichotomy of superconductivity between monolayer {FeS} and {FeSe}},
  author  = {Shigekawa, Koshin and Nakayama, Kosuke and Kuno, Masato and Phan, Giao N. and Owada, Kenta and Sugawara, Katsuaki and Takahashi, Takashi and Sato, Takafumi},
  journal = {Proc. Natl. Acad. Sci. U.S.A.},
  volume  = {116},
  number  = {49},
  pages   = {24470--24474},
  year    = {2019},
  doi     = {10.1073/pnas.1912836116}
}

@article{sadeghi_making_2021,
  title   = {Making {BaZrS3} Chalcogenide Perovskite Thin Films by Molecular Beam Epitaxy},
  author  = {Sadeghi, Ida and Ye, Kevin and Xu, Michael and Li, Y. and LeBeau, James M. and Jaramillo, Rafael},
  journal = {Adv. Funct. Mater.},
  volume  = {31},
  pages   = {2105563},
  year    = {2021},
  doi     = {10.1002/adfm.202105563}
}

@article{alfonso_first-principles_2008,
	title = {First-principles studies of {H2S} adsorption and dissociation on metal surfaces},
	volume = {602},
	copyright = {https://www.elsevier.com/tdm/userlicense/1.0/},
	issn = {00396028},
	url = {https://linkinghub.elsevier.com/retrieve/pii/S0039602808004585},
	doi = {10.1016/j.susc.2008.07.001},
	language = {en},
	number = {16},
	urldate = {2026-10-05},
	journal = {Surf. Sci.},
	author = {Alfonso, Dominic R.},
	month = aug,
	year = {2008},
	pages = {2758--2768},
}

@article{furlong_surface_2010,
	title = {The {Surface} {Chemistry} of {Dimethyl} {Disulfide} on {Copper}},
	volume = {26},
	issn = {0743-7463, 1520-5827},
	url = {https://pubs.acs.org/doi/10.1021/la101769y},
	doi = {10.1021/la101769y},
	language = {en},
	number = {21},
	urldate = {2026-10-05},
	journal = {Langmuir},
	author = {Furlong, Octavio J. and Miller, Brendan P. and Li, Zhenjun and Walker, Joshua and Burkholder, Luke and Tysoe, Wilfred T.},
	month = nov,
	year = {2010},
	pages = {16375--16380},
}

@article{rufael_adsorption_1998,
	title = {Adsorption and {Reaction} of {Dimethyl} {Disulfide} on the {Ni}(111) {Surface}},
	volume = {102},
	issn = {1520-6106, 1520-5207},
	url = {https://pubs.acs.org/doi/10.1021/jp972991h},
	doi = {10.1021/jp972991h},
	language = {en},
	number = {18},
	urldate = {2026-10-05},
	journal = {J. Phys. Chem. B},
	author = {Rufael, T. S. and Huntley, D. R. and Mullins, D. R. and Gland, J. L},
	month = apr,
	year = {1998},
	pages = {3431--3440},
}

@article{granas_oxygen_2012,
  author  = {Gr{\aa}n{\"a}s, Elin and Knudsen, Jan and Schr{\"o}der, Ulrike A. and Gerber, Timm and Busse, Carsten and Arman, Mohammad A. and Schulte, Karina and Andersen, Jesper N. and Michely, Thomas},
  title   = {Oxygen Intercalation under Graphene on {Ir}(111): Energetics, Kinetics, and the Role of Graphene Edges},
  journal = {ACS Nano},
  year    = {2012},
  volume  = {6},
  number  = {11},
  pages   = {9951--9963},
  doi     = {10.1021/nn303548z}
}

@book{eckerlin_group_1971,
  editor    = {Eckerlin, P. and Kandler, H.},
  title     = {Group III: Condensed Matter},
  series    = {Landolt-Börnstein: Numerical Data and Functional Relationships in Science and Technology - New Series},
  volume    = {6},
  year      = {1971},
  publisher = {Springer},
  address   = {Berlin}
}

@book{childs_handbook_1995,
  title={Handbook of Auger Electron Spectroscopy: A Book of Reference Data for Identification and Interpretation in Auger Electron Spectroscopy},
  author={Childs, Kenton D. and Carlson, Brenda A. and LaVan, Lesley A. and Moulder, John F. and Paul, Donald F.},
  edition={3rd},
  year={1995},
  publisher={Physical Electronics Inc.},
  address={Eden Prairie, MN}
}

@article{van_gastel_selecting_2009,
	title = {Selecting a single orientation for millimeter sized graphene sheets},
	volume = {95},
	issn = {0003-6951, 1077-3118},
	url = {https://pubs.aip.org/apl/article/95/12/121901/337832/Selecting-a-single-orientation-for-millimeter},
	doi = {10.1063/1.3225554},
	language = {en},
	number = {12},
	urldate = {2025-11-28},
	journal = {Appl. Phys. Lett.},
	author = {Van Gastel, R. and N’Diaye, A. T. and Wall, D. and Coraux, J. and Busse, C. and Buckanie, N. M. and Meyer Zu Heringdorf, F.-J. and Horn Von Hoegen, M. and Michely, T. and Poelsema, B.},
	month = sep,
	year = {2009},
	pages = {121901},
}

@article{hall_molecular_2018,
  author  = {Hall, Joshua and Pielić, Borna and Murray, Clifford and Jolie, Wouter and Wekking, Tobias and Busse, Carsten and Kralj, Marko and Michely, Thomas},
  title   = {Molecular Beam Epitaxy of Quasi-Freestanding Transition Metal Disulphide Monolayers on van der {Waals} Substrates: A Growth Study},
  journal = {2D Mater.},
  volume  = {5},
  number  = {2},
  pages   = {025005},
  year    = {2018},
  doi     = {10.1088/2053-1583/aaa1c5}
}

@article{pielic_electronic_2021,
	title = {Electronic {Structure} of {Quasi}-{Freestanding} {WS}$_{\textrm{2}}$ /{MoS}$_{\textrm{2}}$ {Heterostructures}},
	volume = {13},
	copyright = {https://doi.org/10.15223/policy-029},
	issn = {1944-8244, 1944-8252},
	url = {https://pubs.acs.org/doi/10.1021/acsami.1c15412},
	doi = {10.1021/acsami.1c15412},
	language = {en},
	number = {42},
	urldate = {2026-09-17},
	journal = {ACS Appl. Mater. Interfaces},
	author = {Pielić, Borna and Novko, Dino and Šrut Rakić , Iva and Cai, Jiaqi and Petrović, Marin and Ohmann, Robin and Vujičić, Nataša and Basletić, Mario and Busse, Carsten and Kralj, Marko},
	month = oct,
	year = {2021},
	pages = {50552--50563},
}

@phdthesis{gavito_thesis_2016,
    author  = {Ramón Bernardo Gavito},
    title   = {Intercalation of Sulfur in Epitaxial Graphene on Ruthenium(0001) Studied by Means of Scanning Tunneling Microscopy and Spetroscopy},
    school  = {Universidad Autónoma de Madrid},
    year    = {2016},
    type    = {PhD thesis}
}

@article{schroder_core_2017,
	title = {Core level shifts of intercalated graphene},
	volume = {4},
	issn = {2053-1583},
	url = {https://iopscience.iop.org/article/10.1088/2053-1583/4/1/015013},
	doi = {10.1088/2053-1583/4/1/015013},
	language = {en},
	number = {1},
	urldate = {2026-09-17},
	journal = {2D Mater.},
	author = {Schröder, Ulrike A and Petrović, Marin and Gerber, Timm and Martínez-Galera, Antonio J and Grånäs, Elin and Arman, Mohammad A and Herbig, Charlotte and Schnadt, Joachim and Kralj, Marko and Knudsen, Jan and Michely, Thomas},
	month = mar,
	year = {2017},
	pages = {015013},
}

@article{coraux_growth_2009,
	title = {Growth of graphene on {Ir}(111)},
	volume = {11},
	issn = {1367-2630},
	url = {https://iopscience.iop.org/article/10.1088/1367-2630/11/2/023006},
	doi = {10.1088/1367-2630/11/2/023006},
	language = {en},
	number = {2},
	urldate = {2026-09-17},
	journal = {New J. Phys.},
	author = {Coraux, Johann and T N'Diaye, Alpha and Engler, Martin and Busse, Carsten and Wall, Dirk and Buckanie, Niemma and Meyer Zu Heringdorf, Frank-J and Van Gastel, Raoul and Poelsema, Bene and Michely, Thomas},
	month = feb,
	year = {2009},
	pages = {023006},
}

@article{muller_domain_1995,
  author  = {Müller, Timo and Heuer, D. and Pfnür, Herbert and Köhler, U.},
  title   = {Domain Walls and Adsorbate-Step Interactions: An {STM} Study of Sulphur Layers on {Ru(0001)}},
  journal = {Surf. Sci.},
  volume  = {347},
  number  = {1-2},
  pages   = {80--96},
  year    = {1996},
  doi     = {10.1016/0039-6028(95)04968-1}
}

@article{pisarra_coverage_2018,
	title = {Coverage evolution of the unoccupied {Density} of {States} in sulfur superstructures on {Ru}(0001)},
	volume = {433},
	issn = {01694332},
	url = {https://linkinghub.elsevier.com/retrieve/pii/S0169433217330027},
	doi = {10.1016/j.apsusc.2017.10.069},
	language = {en},
	urldate = {2026-09-10},
	journal = {Appl. Surf. Sci.},
	author = {Pisarra, M. and Bernardo-Gavito, R. and Navarro, J.J. and Black, A. and Díaz, C. and Calleja, F. and Granados, D. and Miranda, R. and Martín, F. and Vázquez De Parga, A.L.},
	month = mar,
	year = {2018},
	pages = {300--305},
}

@article{bonzel_adsorbate_1973,
	title = {Adsorbate interactions on a {Pt}(110) surface. {I}. {Sulfur} and carbon monoxide},
	volume = {58},
	issn = {0021-9606, 1089-7690},
	url = {https://pubs.aip.org/jcp/article/58/10/4617/784594/Adsorbate-interactions-on-a-Pt-110-surface-I},
	doi = {10.1063/1.1679027},
	language = {en},
	number = {10},
	urldate = {2026-09-10},
	journal = {J. Chem. Phys.},
	author = {Bonzel, H. P. and Ku, R.},
	month = may,
	year = {1973},
	pages = {4617--4624},
}

@article{heegemann_adsorption_1975,
	title = {The adsorption of sulfur on the (100) and (111) faces of platinum; {A} {LEED} and {AES} study},
	volume = {49},
	copyright = {https://www.elsevier.com/tdm/userlicense/1.0/},
	issn = {00396028},
	url = {https://linkinghub.elsevier.com/retrieve/pii/0039602875903349},
	doi = {10.1016/0039-6028(75)90334-9},
	language = {en},
	number = {1},
	urldate = {2026-09-10},
	journal = {Surf. Sci.},
	author = {Heegemann, W. and Meister, K.H. and Bechtold, E. and Hayek, K.},
	month = apr,
	year = {1975},
	pages = {161--180},
}

@article{salmeron_leed-aes_1983,
  author  = {Salmeron, M. and Somorjai, G. A. and Chianelli, R. R.},
  title   = {A {LEED-AES} Study of the Structure of Sulfur Monolayers on the {Mo(100)} Crystal Face},
  journal = {Surf. Sci.},
  volume  = {127},
  number  = {3},
  pages   = {526--540},
  year    = {1983},
  doi     = {10.1016/0039-6028(83)90045-6}
}

@article{dennert_ordered_1992,
	title = {Ordered phases and phase diagram of sulphur adsorbed on {Ru}(001)},
	volume = {271},
	copyright = {https://www.elsevier.com/tdm/userlicense/1.0/},
	issn = {00396028},
	url = {https://linkinghub.elsevier.com/retrieve/pii/0039602892908573},
	doi = {10.1016/0039-6028(92)90857-3},
	language = {en},
	number = {1-2},
	urldate = {2026-09-10},
	journal = {Surf. Sci.},
	author = {Dennert, R. and Sokolowski, M. and Pfnür, H.},
	month = jan,
	year = {1992},
	pages = {1--20},
}

@article{yu_surface_2009,
	title = {Surface segregation of aluminum atoms on {Cu}-9at.\% {Al}(111) studied by {Auger} electron spectroscopy and low energy electron diffraction},
	volume = {603},
	copyright = {https://www.elsevier.com/tdm/userlicense/1.0/},
	issn = {00396028},
	url = {https://linkinghub.elsevier.com/retrieve/pii/S0039602809001137},
	doi = {10.1016/j.susc.2009.01.014},
	language = {en},
	number = {4},
	urldate = {2026-09-10},
	journal = {Surf. Sci.},
	author = {Yu, Yinghui and Sagisaka, Keisuke and Fujita, Daisuke},
	month = feb,
	year = {2009},
	pages = {723--726},
}

@article{pielic_sulfur_2020,
	title = {Sulfur {Structures} on {Bare} and {Graphene}-{Covered} {Ir}(111)},
	volume = {124},
	copyright = {https://doi.org/10.15223/policy-029},
	issn = {1932-7447, 1932-7455},
	url = {https://pubs.acs.org/doi/10.1021/acs.jpcc.9b11641},
	doi = {10.1021/acs.jpcc.9b11641},
	language = {en},
	number = {12},
	urldate = {2026-09-10},
	journal = {J. Phys. Chem. C},
	author = {Pielić, Borna and Hall, Joshua and Despoja, Vito and Rakić, Iva Šrut and Petrović, Marin and Sohani, Ali and Busse, Carsten and Michely, Thomas and Kralj, Marko},
	month = mar,
	year = {2020},
	pages = {6659--6668},
}

@article{wong_tensor_1996,
  author  = {Wong, K. C. and Liu, W. and Saidy, M. and Mitchell, K. A. R.},
  title   = {Tensor {LEED} Analyses for the {$(\sqrt{3}\times\sqrt{3})R30^\circ$} and {$c(4\times2)$} Structures Formed by Sulphur Chemisorbed on the (111) Surface of Rhodium},
  journal = {Surf. Sci.},
  volume  = {345},
  number  = {1-2},
  pages   = {101--109},
  year    = {1996}
}

@article{lerotholi_adsorption_2006,
	title = {The adsorption geometry of sulphur on {Ir}\{100\}: {A} quantitative {LEED} study},
	volume = {600},
	copyright = {https://www.elsevier.com/tdm/userlicense/1.0/},
	issn = {00396028},
	shorttitle = {The adsorption geometry of sulphur on {Ir}\{100\}},
	url = {https://linkinghub.elsevier.com/retrieve/pii/S0039602805013610},
	doi = {10.1016/j.susc.2005.12.019},
	language = {en},
	number = {4},
	urldate = {2026-09-10},
	journal = {Surf. Sci.},
	author = {Lerotholi, T.J. and Held, G. and King, D.A.},
	month = feb,
	year = {2006},
	pages = {880--889},
}

@article{chan_structure_1979,
	title = {The structure of the {$(\sqrt{3}\times\sqrt{3})\mathrm{R}30^\circ$} sulfur overlayer on the iridium (111) surface},
	volume = {71},
	issn = {0021-9606, 1089-7690},
	url = {https://pubs.aip.org/jcp/article/71/10/3988/530140/The-structure-of-the-3-3-R30-sulfur-overlayer-on},
	doi = {10.1063/1.438153},
	language = {en},
	number = {10},
	urldate = {2026-09-10},
	journal = {J. Chem. Phys.},
	author = {Chan, C.-M. and Weinberg, W. H.},
	month = nov,
	year = {1979},
	pages = {3988--3990},
}

@article{berndt_leed_1982,
	title = {A {LEED} analysis of c(2x2){S} on {Pd}(100)},
	volume = {117},
	copyright = {https://www.elsevier.com/tdm/userlicense/1.0/},
	issn = {01672584},
	url = {https://linkinghub.elsevier.com/retrieve/pii/0167258482905709},
	doi = {10.1016/0167-2584(82)90570-9},
	language = {en},
	number = {1-3},
	urldate = {2026-09-10},
	journal = {Surf. Sci. Lett.},
	author = {Berndt, W. and Hora, R. and Scheffler, M.},
	month = may,
	year = {1982},
	pages = {A199},
}

@article{fischer_adsorption_1977,
	title = {The adsorption of sulfur on the platinum (100) surface},
	volume = {69},
	copyright = {https://www.elsevier.com/tdm/userlicense/1.0/},
	issn = {00396028},
	url = {https://linkinghub.elsevier.com/retrieve/pii/0039602877901595},
	doi = {10.1016/0039-6028(77)90159-5},
	language = {en},
	number = {1},
	urldate = {2026-09-10},
	journal = {Surf. Sci.},
	author = {Fischer, Traugott E. and Kelemen, Simon R.},
	month = dec,
	year = {1977},
	pages = {1--22},
}

@article{jürgens_adsorbate_1994,
  author  = {Jürgens, D. and Held, G. and Pfnür, H.},
  title   = {Adsorbate Induced Relaxations of {S/Ru(0001)}: {$p(2\times2)$} and {$p(\sqrt{3}\times\sqrt{3})R30^\circ$} Structures},
  journal = {Surf. Sci.},
  volume  = {303},
  number  = {1-2},
  pages   = {77--88},
  year    = {1994},
  doi     = {10.1016/0039-6028(94)90621-1}
}

@article{yoon_leed_1998,
	title = {An {LEED} and {STM} study of the structures formed by sulfur on the {Rh}(111) surface},
	volume = {395},
	copyright = {https://www.elsevier.com/tdm/userlicense/1.0/},
	issn = {00396028},
	url = {https://linkinghub.elsevier.com/retrieve/pii/S0039602897006316},
	doi = {10.1016/S0039-6028(97)00631-6},
	language = {en},
	number = {2-3},
	urldate = {2026-09-16},
	journal = {Surf. Sci.},
	author = {Yoon, H.A. and Salmeron, M. and Somorjai, G.A.},
	month = jan,
	year = {1998},
	pages = {268--279},
}

@article{kelly_adsorption_1988,
  author  = {Kelly, D. G. and Gellman, A. J. and Salmeron, M. and Somorjai, G. A. and Maurice, V. and Huber, M. and Oudar, J.},
  title   = {The Adsorption and Coadsorption of Sulfur and Carbon Monoxide on Rhenium Single Crystal Surfaces},
  journal = {Surf. Sci.},
  volume  = {204},
  number  = {1-2},
  pages   = {1--25},
  year    = {1988},
  doi     = {10.1016/0039-6028(88)90264-6}
}

@article{choudhury_epitaxial_2020,
	title = {Epitaxial {Growth} of {Two}-{Dimensional} {Layered} {Transition} {Metal} {Dichalcogenides}},
	volume = {50},
	issn = {1531-7331, 1545-4118},
	url = {https://www.annualreviews.org/doi/10.1146/annurev-matsci-090519-113456},
	doi = {10.1146/annurev-matsci-090519-113456},
	language = {en},
	number = {1},
	urldate = {2026-09-17},
	journal = {Annu. Rev. Mater. Res.},
	author = {Choudhury, Tanushree H. and Zhang, Xiaotian and Al Balushi, Zakaria Y. and Chubarov, Mikhail and Redwing, Joan M.},
	month = jul,
	year = {2020},
	pages = {155--177},
}

@article{murray_comprehensive_2019,
	title = {Comprehensive tunneling spectroscopy of quasifreestanding {MoS} 2 on graphene on {Ir}(111)},
	volume = {99},
	issn = {2469-9950, 2469-9969},
	url = {https://link.aps.org/doi/10.1103/PhysRevB.99.115434},
	doi = {10.1103/PhysRevB.99.115434},
	language = {en},
	number = {11},
	urldate = {2026-09-17},
	journal = {Phys. Rev. B},
	author = {Murray, Clifford and Jolie, Wouter and Fischer, Jeison A. and Hall, Joshua and Van Efferen, Camiel and Ehlen, Niels and Grüneis, Alexander and Busse, Carsten and Michely, Thomas},
	month = mar,
	year = {2019},
	pages = {115434},
}

@article{pielic_probing_2024,
	title = {Probing the interplay of interactions, screening and strain in monolayer {MoS2} via self-intercalation},
	volume = {8},
	issn = {2397-7132},
	url = {https://www.nature.com/articles/s41699-024-00488-3},
	doi = {10.1038/s41699-024-00488-3},
	language = {en},
	number = {1},
	urldate = {2026-09-17},
	journal = {npj 2D Mater. Appl.},
	author = {Pielić, Borna and Mužević, Matko and Novko, Dino and Cai, Jiaqi and Bremerich, Alice and Ohmann, Robin and Kralj, Marko and Šrut Rakić, Iva and Busse, Carsten},
	month = sep,
	year = {2024},
	pages = {61},
}

@article{bernard_rodriguez_adsorption_2018,
	title = {Adsorption and diffusion of sulfur on the (111), (100), (110), and (211) surfaces of {FCC} metals: {Density} functional theory calculations},
	volume = {149},
	issn = {0021-9606, 1089-7690},
	shorttitle = {Adsorption and diffusion of sulfur on the (111), (100), (110), and (211) surfaces of {FCC} metals},
	url = {https://pubs.aip.org/jcp/article/149/20/204701/197115/Adsorption-and-diffusion-of-sulfur-on-the-111-100},
	doi = {10.1063/1.5063464},
	language = {en},
	number = {20},
	urldate = {2026-11-11},
	journal = {J. Chem. Phys.},
	author = {Bernard Rodríguez, Christopher R. and Santana, Juan A.},
	month = nov,
	year = {2018},
	pages = {204701},
}

@article{zeppenfeld_diffraction_1988,
	title = {Diffraction from domain-wall systems},
	volume = {38},
	copyright = {http://link.aps.org/licenses/aps-default-license},
	issn = {0163-1829},
	url = {https://link.aps.org/doi/10.1103/PhysRevB.38.3918},
	doi = {10.1103/PhysRevB.38.3918},
	language = {en},
	number = {6},
	urldate = {2026-11-11},
	journal = {Phys. Rev. B},
	author = {Zeppenfeld, Peter and Kern, Klaus and David, Rudolf and Comsa, George},
	month = aug,
	year = {1988},
	pages = {3918--3924},
}

@article{kuntze_adsorbate-induced_2000,
	title = {Adsorbate-induced reconstruction and overlayer structures of sulfur on {Ir}(110): {An} {STM} study},
	volume = {62},
	issn = {0163-1829, 1095-3795},
	shorttitle = {Adsorbate-induced reconstruction and overlayer structures of sulfur on {Ir}(110)},
	url = {https://link.aps.org/doi/10.1103/PhysRevB.62.4681},
	doi = {10.1103/PhysRevB.62.4681},
	language = {en},
	number = {7},
	urldate = {2026-09-17},
	journal = {Phys. Rev. B},
	author = {Kuntze, J. and Speller, S. and Heiland, W.},
	month = aug,
	year = {2000},
	pages = {4681--4685},
}

@article{williams_adsorption_1979,
	title = {THE ADSORPTION OF SULFUR ON THE RECONSTRUCTED Ir(110)-(1 X 2) SURFACE},
	volume = {81},
	language = {en},
	journal = {Surf. Sci.},
	author = {Williams, E. D. and Chan, C.-M. and Weinberg, W.H.},
	year = {1979},
	pages = {L309--L314},
}

@article{foord_sulphur_1985,
	title = {Sulphur Adsorption and Sulphide Growth on Rh(111)},
	volume = {164},
	language = {en},
	journal = {Surf. Sci.},
	author = {Foord, J.S. and Reynolds, A.E.},
	year = {1985},
	pages = {640--648},
}

@article{schwennicke_structure_1994,
	title = {The structure of dense sulphur layers on Ru (0001)  I. The c (2 x 4) structure},
	volume = {316},
	language = {en},
	journal = {Surf. Sci.},
	author = {Schwennicke, C and Jürgens, D and Held, G and Pfnür, H},
	year = {1994},
	pages = {81--91},
}

\end{document}